%% file: main.tex
\documentclass[sigplan,10pt]{acmart}
\renewcommand\footnotetextcopyrightpermission[1]{}
\usepackage{subcaption}
\usepackage{tikz}
\usetikzlibrary{arrows.meta,calc}
\usepackage{enumitem}
\usepackage{xspace}
\usepackage{cleveref}

\newcommand{\slice}{slice\xspace}
\newcommand{\slices}{slices\xspace}
\newcommand{\Slice}{Slice\xspace}
\newcommand{\Slices}{Slices\xspace}

\begin{document}

\title{Efficient Serving of LLM Agents on MoE Models}

\author{Jungwoo Kim}
\authornote{Work partially done during an internship at Microsoft.}
\affiliation{\institution{Stanford University}\country{USA}}
\email{jungwkim@stanford.edu}
\author{Mirian Hipolito Garcia}
\affiliation{\institution{Microsoft}\country{USA}}
\email{mirianh@microsoft.com}
\author{Daniel Madrigal Diaz}
\affiliation{\institution{Microsoft}\country{USA}}
\email{danielmad@microsoft.com}
\author{Kunle Olukotun}
\affiliation{\institution{Stanford University}\country{USA}}
\email{kunle@stanford.edu}
\author{Srikant Bharadwaj}
\affiliation{\institution{Microsoft}\country{USA}}
\email{srikant.bharadwaj@microsoft.com}
\author{Ren{\'e}e St. Amant}
\affiliation{\institution{Microsoft}\country{USA}}
\email{reneestamant@microsoft.com}

\begin{abstract}
\input{sections/abstract}
\end{abstract}

\maketitle
\pagestyle{plain}

\input{sections/introduction}

\input{sections/background}

\input{sections/motivation}
\input{sections/design}

\input{sections/dispatch}

\input{sections/provisioning}

\input{sections/impl}
\input{sections/evaluation}

\input{sections/relatedwork}

\input{sections/conclusion}

\bibliographystyle{ACM-Reference-Format}
\bibliography{references}

\end{document}

%% file: sections/abstract.tex
With the widespread adoption of LLM agents, cloud inference engines increasingly serve agentic workflows on Mixture-of-Experts (MoE) models.
However, since prior work addresses agentic workflows and MoE serving optimization
separately, serving systems typically handle their bottleneck of expert data movement without exploiting higher-level agentic workflow behavior.
We introduce the \emph{\slice}, an abstraction of an LLM request's role in an agentic workflow, and show that each \slice prefers to activate its own block of experts.
As the serving engine knows the \slices of each request before generation, we propose a system that
lets the \slice rather than the request determine where each token is generated.
\Slice-aware request dispatch
increases expert locality by steering each \slice to a dedicated GPU pool.
Since the expert working set of each pool is known before its requests arrive, the pool provisions it
in advance to exploit the increased locality, both in the case of HBM backed by CPU DRAM and across HBM in a multi-GPU scenario.
We implement our system in SGLang, and, under the same TBT budget, it improves the decode throughput by up to 1.40$\times$ under expert parallelism, 1.45$\times$ with CPU DRAM offloading and 1.39$\times$ on single-GPU instances.

%% file: sections/introduction.tex
\section{Introduction}
\label{sec:introduction}

\begin{figure}[t]
\centering
\resizebox{\columnwidth}{!}{\input{figures/agent_requests}}
\caption{LLM requests that a serving engine receives from many agents. The Researcher agent is open to show an example of a ReAct workflow: its stages (gray boxes) and tool call (white box) in a control loop. Besides the system and user prompts, each request carries agentic metadata, such as the agent workflow name, the stage that issues it, and the iteration of its control loop.}
\label{fig:agent-requests}
\end{figure}
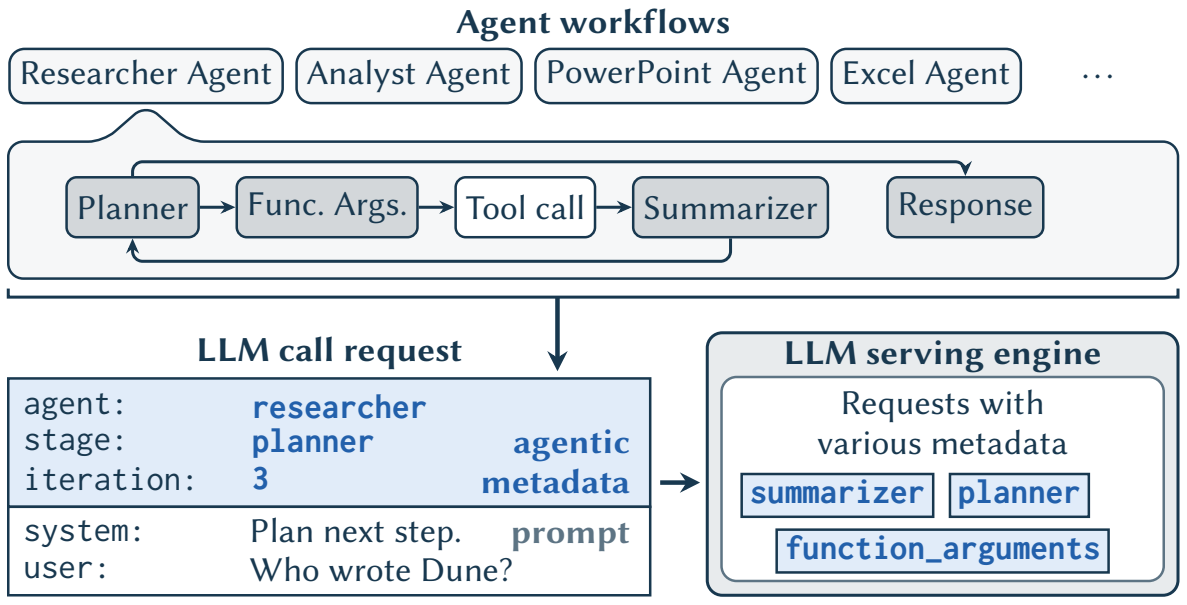

Advances in reasoning and tool use have established LLM agents as a major application class~\cite{react, lats, aider}.
Agents execute tasks via workflows consisting of multiple LLM and tool calls rather than a single LLM call.
These requests are typically sent to model and inference providers that aggregate requests from many users worldwide.
Despite different characteristics across LLM requests in agent workflows, current inference engines process them uniformly (\Cref{fig:agent-requests}).

Meanwhile, state-of-the-art LLMs increasingly adopt a Mixture-of-Experts (MoE) architecture~\cite{gptoss,glm,qwen}, activating a subset of experts per token such that model parameters scale without proportional computation.
When weights exceed a single GPU's HBM capacity, experts are distributed across GPUs or offloaded to CPU DRAM, placing data movement on the critical path.
Runtime selection of each token's active experts makes this movement difficult to plan in advance.

The combination of increasing agentic workflow adoption and frontier LLMs' convergence on MoE architectures brings inference serving challenges and opportunities to large-scale deployments.
Prior work addresses optimizations for agentic workflows and MoE execution separately.
Systems for serving agent workflows use request dependencies to decide when each request runs, but overlook the execution characteristics of MoE models~\cite{autellix, parrot}.
In contrast, MoE serving systems optimize mechanisms distinguishing MoE from dense LLMs without considering agentic workflow behavior~\cite{megascaleinfer, lina, fiddler, ktransformers, moelightning}.
The intersection has remained largely unexplored despite agentic workflow behavior being already available to the serving engine.

This paper shows that the structure of agentic workflows is an important source of request heterogeneity that can serve as a key to efficient MoE serving.
We introduce the \emph{\slice}, an abstraction of an LLM call's role in a workflow.
A \slice is defined as tokens
sharing a (stage, phase) pair. A \emph{stage} is a workflow step that issues a role-specific LLM request, such as planning the next action, summarizing tool output, or synthesizing responses. The \emph{phase} is prefill, reason, or answer.
Across various agents, datasets, and MoE models, our characterization establishes that each \slice owns a distinct expert block, although no expert was trained for an agent role.
Two single-\slice batches share far more hot experts when their \slices match than when they differ, with a median Jaccard similarity of 0.72 versus 0.32.

The serving engine knows every token's \slice before generation without reading any token: the agent framework can pass the \emph{stage} with each request, and the reasoning parser tracks the phase.

To exploit this pattern, this paper
lets the \slice rather than the request determine where each token is generated.
\Slice-aware request dispatch steers each \slice to a dedicated GPU pool, so that each batch composition stays within the expert block of a single \slice.
We call this property \emph{expert locality}.
Unlike prior work's grouping of requests with similar expert locality~\cite{eldr, sem-moe} that
reads the tokens of each request and keeps the request in its group until it completes, our dispatch decides even before prefill and follows each request across \slices.
As a request changes its \slice at \texttt{</think>}, we use reason-answer disaggregation to move
the request to the pool of its answer \slice, extending PD disaggregation into decode at a cost of at most 0.22\% of a decode step.
Since
large-scale inference providers aggregate requests from many users, we assume every \slice carries enough traffic to sustain its own pool~\cite{capeff-isolation}.

With expert locality in place, the expert working set of each pool follows its \slice and is known before its requests arrive.
Each pool can therefore plan its data movement in advance, instead of reacting to the router or averaging over all requests.
Under CPU DRAM offloading, \slice-aware expert caching keeps the working set of each \slice in HBM.
Under expert parallelism, \slice-aware expert placement spreads the working set of each \slice across the GPUs that share it.

We implement the design in SGLang and evaluate it with three agents on five workloads under CPU DRAM offloading, expert parallelism, and a single GPU.
Under the same budget of time between tokens (TBT), the design improves the decode throughput by 1.06--1.40$\times$ under expert parallelism and by 1.07--1.45$\times$ under CPU DRAM offloading.
It also improves the prefill throughput by up to 1.21$\times$ under a budget of 1\,s for the time to first token (TTFT) with CPU DRAM offloading.
Slice-aware dispatching alone in a single GPU improves throughput by 1.09--1.39$\times$ even when every GPU holds the whole model.

The main contributions of this paper are as follows:
\begin{itemize}[nosep]
    \item We introduce the \slice, an abstraction that represents the role of an LLM request in an agentic workflow by its stage and phase, and establish that each \slice activates its own block of experts. We also propose that the API between agent frameworks and inference engines carry the stage,
    letting the engine know each \slice's expert working set before its tokens are generated.
    \item On this abstraction, we build \slice-aware request dispatch, a scheduling scheme that
     lets the \slice rather than the request determine the GPU pool and thereby
     extends PD disaggregation to the boundary between reasoning and answering. We further provision
   the expert working set of each \slice on its GPUs in advance: the experts held in HBM under CPU DRAM offloading, and the assignments of experts to GPUs under expert parallelism.
    \item We implement \slice-aware dispatch and expert provisioning in SGLang and evaluate them under expert parallelism across GPUs, CPU DRAM offloading, and a single GPU. At equal TBT, they improve throughput by up to 1.40$\times$, 1.45$\times$, and 1.39$\times$, respectively.
\end{itemize}

%% file: figures/agent_requests.tex
\begin{tikzpicture}
\definecolor{aredge}{HTML}{18384F}%
\definecolor{arstage}{HTML}{D3D7DA}%
\definecolor{arblue}{HTML}{2A78D6}%
\tikzset{
  artext/.style={font=\scriptsize\sffamily, text=aredge, inner sep=1pt},
  aragent/.style={draw=aredge, fill=aredge!4, line width=0.5pt, rounded corners=3pt},
  arname/.style={artext, font=\scriptsize\sffamily\bfseries},
  arstage/.style={draw=aredge, fill=arstage, line width=0.5pt, rounded corners=2pt,
                  font=\scriptsize\sffamily, text=aredge, align=center, inner sep=2pt, minimum height=0.42cm},
  artool/.style={arstage, fill=white},
  arloop/.style={draw=aredge!60, line width=0.6pt, dashed, rounded corners=5pt},
  arflow/.style={draw=aredge, line width=0.6pt, -{Stealth[length=3pt,width=2.6pt]}},
  arsend/.style={draw=aredge, line width=0.9pt, -{Stealth[length=4pt,width=4pt]}},
  armeta/.style={draw=aredge, fill=arblue!14, line width=0.5pt},
  arbody/.style={draw=aredge, fill=white, line width=0.5pt},
  arengine/.style={draw=aredge, fill=aredge!10, line width=0.6pt, rounded corners=3pt},
  arpool/.style={draw=aredge!70, fill=white, line width=0.5pt, rounded corners=3pt},
  arpooltext/.style={artext, align=center},
  archip/.style={armeta, font=\scriptsize\ttfamily\bfseries, text=arblue!80!black, anchor=west,
                 inner xsep=1.6pt, inner ysep=0pt, text height=1.6mm, text depth=0.5mm, minimum height=0.3cm},
  arkey/.style={font=\scriptsize\ttfamily, text=aredge, anchor=west, inner sep=0pt},
  arval/.style={arkey, font=\scriptsize\ttfamily\bfseries, text=arblue!80!black},
  arlabel/.style={artext, font=\scriptsize\sffamily\bfseries, align=right, anchor=north east},
}%
\node[arname] at (4.1,4.0) {Agent workflows};
\node[aragent, artext, minimum height=0.38cm, inner xsep=0.07cm, anchor=west] (ag1) at (0,3.64)                    {Researcher Agent};
\node[aragent, artext, minimum height=0.38cm, inner xsep=0.07cm, anchor=west] (ag2) at ($(ag1.east)+(0.08,0)$) {Analyst Agent};
\node[aragent, artext, minimum height=0.38cm, inner xsep=0.07cm, anchor=west] (ag3) at ($(ag2.east)+(0.08,0)$) {PowerPoint Agent};
\node[aragent, artext, minimum height=0.38cm, inner xsep=0.07cm, anchor=west] (ag4) at ($(ag3.east)+(0.08,0)$) {Excel Agent};
\node[artext] at ($(ag4.east)!0.5!(8.2,3.64)$) {\dots};
\draw[aragent] (0,2.22) -- (0,3.18) -- ([xshift=-0.3cm]ag1.south |- 0,3.18) -- (ag1.south) -- ([xshift=0.3cm]ag1.south |- 0,3.18) -- (8.2,3.18) -- (8.2,2.22) -- cycle;
\node[arstage, anchor=west] (pl)  at (0.4,2.72)               {Planner};
\node[arstage, anchor=west] (fa)  at ($(pl.east)+(0.25,0)$)   {Func. Args.};
\node[artool,  anchor=west] (tc)  at ($(fa.east)+(0.25,0)$)   {Tool call};
\node[arstage, anchor=west] (sum) at ($(tc.east)+(0.25,0)$)   {Summarizer};
\node[arstage, anchor=west] (rsp) at ($(sum.east)+(0.4,0)$)   {Response};
\draw[arflow] (pl) -- (fa);
\draw[arflow] (fa) -- (tc);
\draw[arflow] (tc) -- (sum);
\draw[arflow, rounded corners=2pt] (sum.south) -- ++(0,-0.16) -| (pl.south);
\draw[arflow, rounded corners=2pt] (pl.north) -- ++(0,0.1) -| (rsp.north);

\draw[aredge, line width=0.6pt] (0,2.15) -- (0,2.09) -- (8.2,2.09) -- (8.2,2.15);
\draw[arsend] (3.85,2.09) -- (3.85,1.57);

\node[arname] at (2.25,1.7) {LLM call request};
\draw[armeta] (0,0.62) rectangle (4.5,1.52);
\draw[arbody] (0,0) rectangle (4.5,0.62);
\foreach \y/\k/\v in {1.32/agent:/researcher, 1.07/stage:/planner, 0.82/iteration:/3} {
  \node[arkey] at (0.1,\y) {\k};
  \node[arval] at (1.7,\y) {\v};
}
\node[arlabel, text=arblue!80!black] at (4.4,1.2) {agentic\\metadata};
\node[arkey] at (0.1,0.43) {system:};
\node[artext, anchor=west] at (1.65,0.43) {Plan next step.};
\node[arkey] at (0.1,0.18) {user:};
\node[artext, anchor=west] at (1.65,0.18) {Who wrote Dune?};
\node[arlabel, text=aredge!70] at (4.4,0.55) {prompt};

\draw[arsend] (4.57,0.79) -- (4.85,0.79);
\draw[arengine] (4.9,0) rectangle (8.2,1.84);
\node[arname] at (6.55,1.67) {LLM serving engine};
\draw[arpool] (5.0,0.1) rectangle (8.1,1.53);
\node[arpooltext, anchor=north] at (6.55,1.48) {Requests with\\various metadata};
\node[archip] (c1) at (5.1325,0.7) {summarizer};
\node[archip] at ([xshift=1mm]c1.east) {planner};
\node[archip, anchor=center] at (6.55,0.31) {function\_arguments};
\end{tikzpicture}%

%% file: sections/background.tex
\section{Background}
\label{sec:background}

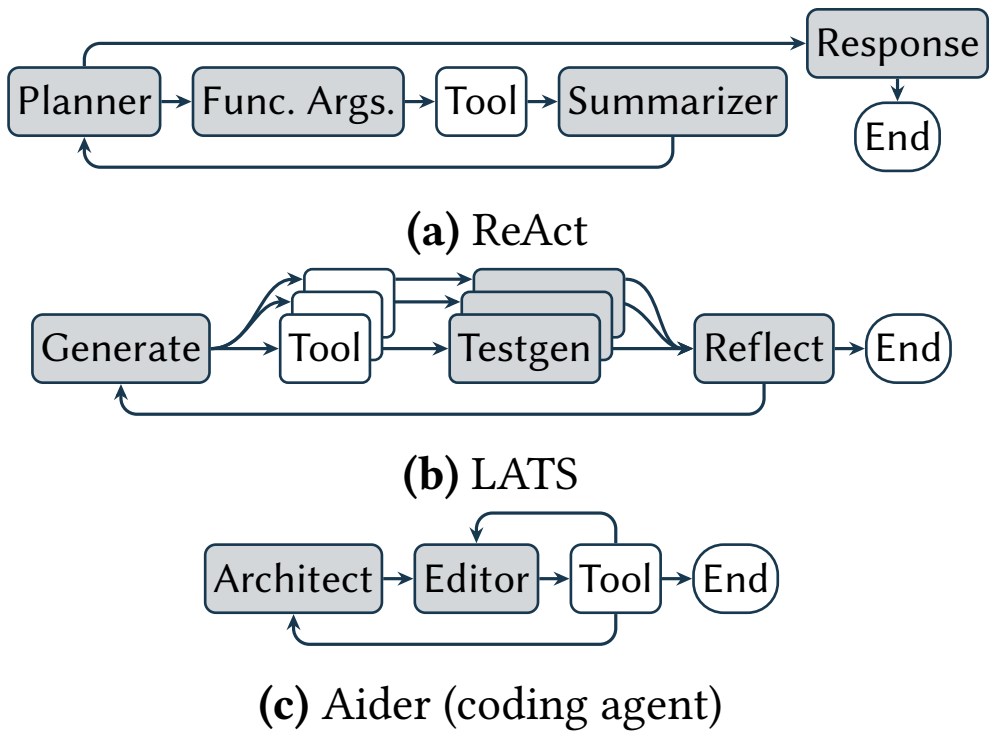
\begin{figure}[t]
\centering
\input{figures/agent_workflows}
\caption{Example AI agent workflows: (a) ReAct~\cite{react}, (b) LATS~\cite{lats}, and (c) Aider~\cite{aider}. Gray and white boxes denote LLM and tool call stages.
Each workflow can be implemented in multiple ways.}
\label{fig:agent-engines}
\end{figure}

\begin{figure*}[t]
\centering
\includegraphics[width=\textwidth]{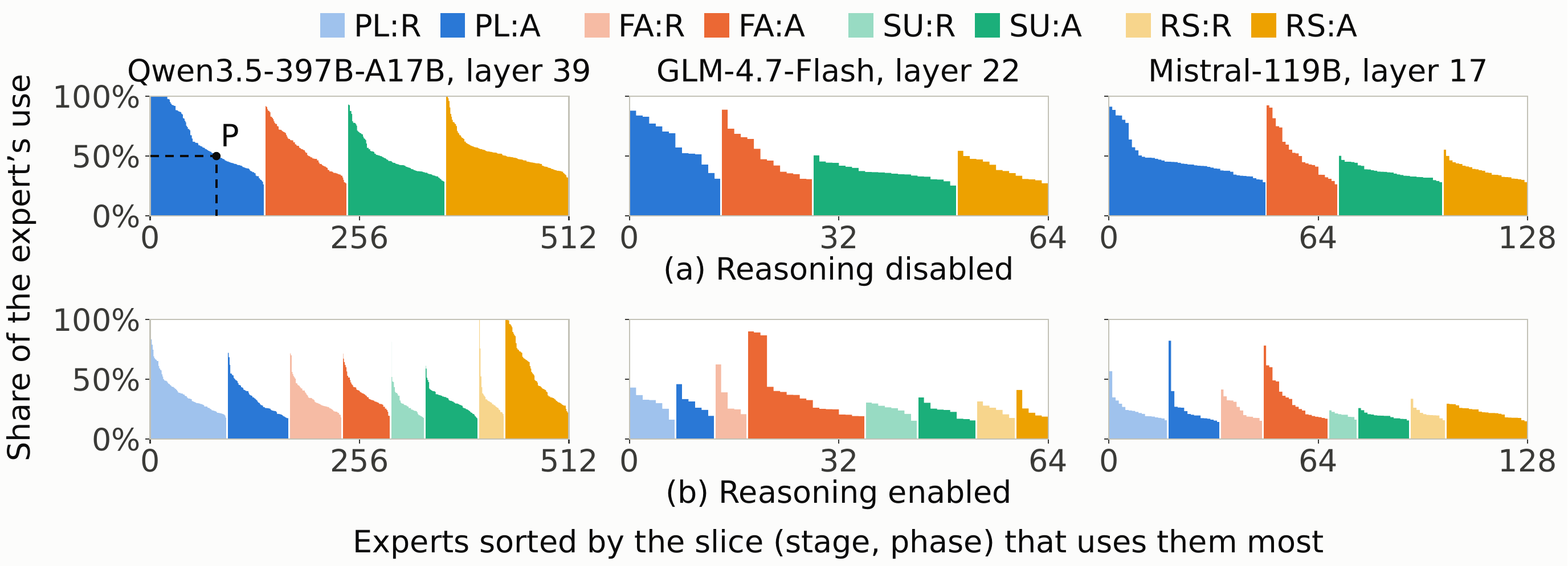}
\caption{Expert ownership in ReAct on HotpotQA with reasoning disabled (a) and enabled (b).
Each bar is an expert in each layer, colored by its owner \slice that uses it most, with height showing the owner's usage share after per-\slice normalization.
At $P$, the planner owns the expert and accounts for half its activations.
Experts are sorted by owner, then share; the x-axis gives ranks, not expert indices.
Stages: planner (PL), function arguments (FA), summarizer (SU), respond (RS). Phases: reason (R), answer (A).}
\label{fig:pattern}
\end{figure*}

\textbf{Agentic Workflows.}
\label{sec:bg-agent}
An \emph{agent workflow} solves a task through a sequence of tool calls and \emph{stages} connected by a control loop (\Cref{fig:agent-engines}).
Each stage issues an LLM request with its own role, prompt template, and output format, and passes its outputs to subsequent stages.
Since the workflow program knows each LLM call's stage, prior work exposes such program-level information to the serving engine~\cite{autellix,parrot}.

\textbf{MoE Serving.}
\label{sec:bg-moe}
An MoE layer replaces the dense feed-forward network with many experts and a router that activates a few of them per token.
Since modern MoE models incorporate more experts~\cite{gptoss,glm,qwen}, their parameters often exceed the HBM capacity of a single GPU, and two approaches serve such models.

Expert parallelism (EP) assigns experts to GPUs and dispatches each token to the GPUs of its experts at each MoE layer.
Tensor parallelism partitions each expert across GPUs, requiring per-layer all-reduce synchronization.
To mitigate stragglers from skewed routing, systems replicate or relocate popular experts~\cite{lina, deepseek-v3}.

CPU DRAM offloading keeps all experts in CPU DRAM so that a single GPU can serve the model.
The GPU holds the non-expert parameters and the KV cache in HBM and caches a subset of the experts in the remaining HBM~\cite{fiddler,moe-infinity}.
The GPU reads each activated expert that misses this HBM expert cache from CPU DRAM over the slower CPU--GPU link.

Inference engines such as SGLang~\cite{sglang} support both approaches.
Both must read every activated expert from its location, yet the router determines each token's experts only when it reaches each layer.

\textbf{Prefill-Decode (PD) Disaggregation.}
\label{sec:bg-infra}
LLM inference has two phases~\cite{efficient-scaling,sarathi-serve}.
\emph{Prefill} processes all prompt tokens and determines the time to first token (TTFT).
\emph{Decode} generates one token per request in each forward pass and determines the time between tokens (TBT).
To avoid interference between the two phases, PD disaggregation assigns them to separate GPUs and transfers the KV cache of each request from a prefill worker to a decode worker~\cite{distserve,splitwise}.

%% file: figures/agent_workflows.tex
\input{figures/agent_workflows_general}

\subcaptionbox{Aider (coding agent)}{%
\begin{tikzpicture}
  \node[rwstage] (arch) at (0,0)                          {Architect};
  \node[rwstage] (edit) at ($(arch.east)+(0.2,0)$)        {Editor};
  \node[rwtool]  (tool) at ($(edit.east)+(0.2,0)$)        {Tool};
  \node[rwterm]  (end)  at ($(tool.east)+(0.2,0)$)        {End};
  \draw[rwflow] (arch) -- (edit);
  \draw[rwflow] (edit) -- (tool);
  \draw[rwflow] (tool) -- (end);
  \draw[rwloop] (tool.north) -- ++(0,0.2) -| (edit.north);
  \draw[rwloop] (tool.south) -- ++(0,-0.2) -| (arch.south);
\end{tikzpicture}}

%% file: sections/motivation.tex
\section{Expert Activation in Agentic Workflows}
\label{sec:motivation}

\subsection{\Slices of Agentic Workflows}
\label{sec:mot-slice}

Widespread LLM agent adoption brings LLM requests from many agents to cloud serving engines as shown in \Cref{fig:agent-requests}.
As frontier LLMs increasingly adopt MoE architectures, these engines serve agentic workflows on MoE models.
However, prior work studies agentic and MoE serving separately, missing opportunities for efficiency at their intersection.
We therefore study efficient serving of agent workflows on MoE models in cloud serving engines.

To study this intersection, we introduce the \emph{\slice}, an abstraction of an LLM call's role in an agentic workflow, defined as tokens sharing a (stage, phase) pair.
\emph{Stages} denote the LLM call's functional role in the workflow.
We extend an LLM request's heterogeneous serving \emph{phases} from two (\Cref{sec:bg-infra}) into three -- \emph{prefill}, \emph{reason}, and \emph{answer} -- by further delineating the execution-relevant phases of decode.
Reasoning models decode a \emph{reason} phase bounded by \texttt{<think>} and \texttt{</think>} before an \emph{answer} phase~\cite{deepseek-r1}.
A request's stage stays fixed, whereas its phase changes at \texttt{</think>}.
The serving engine can know each token's stage and phase in advance.
Its reasoning parser already detects phase boundaries online~\cite{sglang,vllm}.
Furthermore, the agent workflow can supply each call's stage via the API, enabling the serving engine to identify \slices.

\subsection{Each \Slice Activates Its Own Experts}
\label{sec:mot-pattern}

\textbf{Methodology.}
We use SGLang~\cite{sglang} to record each decode token's activated experts at each layer for the agent workflows, datasets, and MoE models explained in \Cref{sec:eval-setup}.
We refer to Qwen3.5-35B-A3B, Qwen3.5-122B-A10B, Qwen3.5-397B-A17B, and Mistral-Small-4-119B as \textit{Qwen-35B}, \textit{Qwen-122B}, \textit{Qwen-397B}, and \textit{Mistral-119B}, respectively.
For each expert of a layer, its \emph{owner} is the \slice whose tokens activate it with the highest probability.
We focus on decode tokens in this study, as a prefill chunk processes many tokens at once and thus activates most experts of a layer; \Cref{sec:eval-prefill} discusses how this study is applied to the prefill phase.

\textbf{Pattern across stages.}
\Cref{fig:pattern} (a) shows that, with reasoning disabled, each stage owns its own \emph{expert block}: experts it uses more than any other stage.
Although all stages of a task work on the same question and no expert is trained for an agent role, stages exhibit expert activation patterns shaped by what a stage does in the workflow.
In the depicted layers, 49\%, 30\%, and 18\% of activated experts in Qwen-397B, GLM-4.7-Flash, and Mistral-119B, respectively, are \emph{specialized}: their owner stage's tokens select them at least twice as often as an average stage's tokens.
Across all layers, these proportions are 27\%, 14\%, and 10\%, respectively.

A low-traffic stage can still own a large block, which global expert frequency underrepresents by weighting stages by traffic.
In Qwen-397B, the respond stage issues 16\% of the requests but owns 23\% of the activated experts across all layers, and 13\% of activated experts are specialized to it.

\textbf{Pattern across phases.}
\Cref{fig:pattern} (b) shows that, with reasoning enabled, each stage's expert block splits into reason and answer blocks.
Experts specializing in one of eight \slices account for 80\% of activated experts in Qwen-397B, 59\% in GLM-4.7-Flash and 29\% in Mistral-119B in the depicted layers.
Across all layers, these proportions are 54\%, 32\% and 21\%, respectively.
A request thus switches expert blocks at \texttt{</think>}, although it is the scheduling unit of current serving systems.
Since grouping requests by stage alone would mix two blocks in every batch, our \slice abstraction also includes the phase.

\begin{figure}[t]
\centering
\includegraphics[width=\columnwidth]{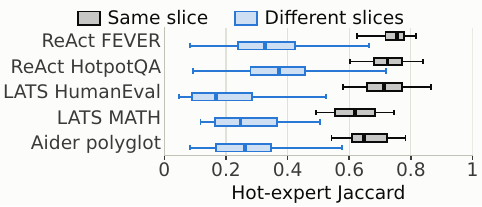}
\caption{Hot-expert Jaccard between two 16-request batches per workflow and dataset across all evaluated configurations. Boxes show the 25th–75th percentiles, internal lines the medians, and whiskers the minima and maxima.}
\label{fig:robust}
\end{figure}

\subsection{The Generality of the Pattern}

\label{sec:mot-robust}

The pattern in \Cref{fig:pattern} appears in every evaluated agent workflow, dataset, and model configuration.
We quantify expert activation similarity within and across \slices using \emph{hot-expert Jaccard} ($J$).
Consider two batches $X$ and $Y$, each containing requests from one \slice, which may be the same or different across batches.
Let $X_l$ and $Y_l$ contain each batch's most frequently activated eighth of experts in layer $l$.
Over $L$ layers, $J = \frac{1}{L}\sum_{l=1}^{L} |X_l \cap Y_l| / |X_l \cup Y_l|$; larger $J$ indicates more shared hot experts and thus more similar activation patterns.
We denote the batch size by $B$.

In \Cref{fig:robust}, same-\slice batches ($B=16$) share far more hot experts than cross-\slice batches, with a median $J$ of 0.72 versus 0.32.
Every cross-\slice pair has lower $J$ than same-\slice batches in every configuration, indicating stable hot experts across a \slice's requests.

%% file: sections/design.tex
\section{System Overview}
\label{sec:design}
\label{sec:mot-opportunity}

\begin{figure}[t]
\centering
\includegraphics[width=\columnwidth]{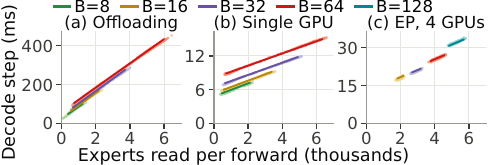}
\caption{Decode step time versus the number of experts read per forward pass, summed across MoE layers, with FP8 weights.
(a) Qwen-397B on one B300 with CPU DRAM offloading.
(b) Qwen-35B on one H100.
(c) Qwen-397B with EP across four H200s, counting the busiest GPU of each layer.
Dots denote forward passes; lines show linear fits per batch size $B$.
}
\label{fig:step-vs-reads}
\end{figure}

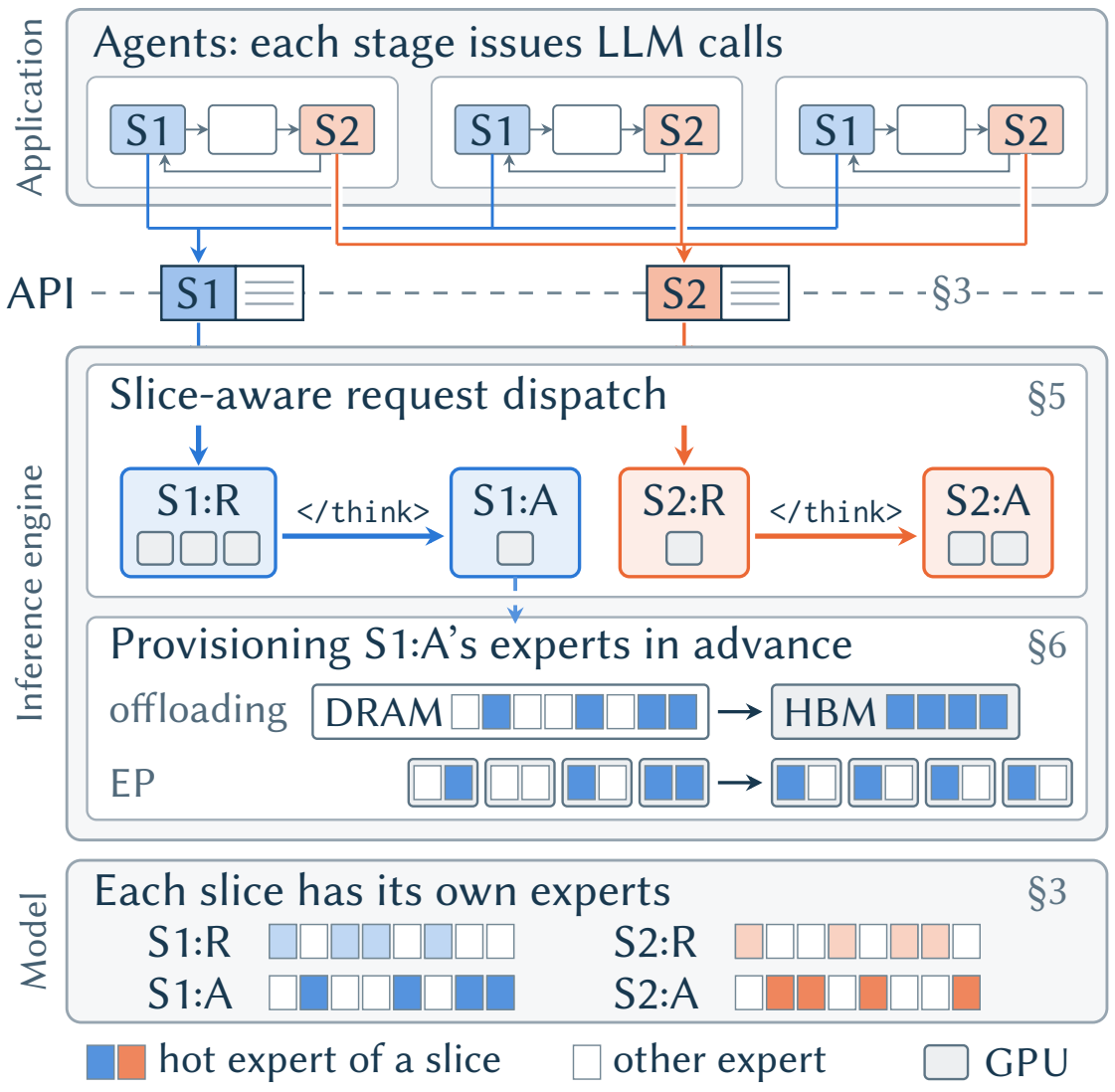
\begin{figure}[t]
\centering
\resizebox{\columnwidth}{!}{\input{figures/system_overview}}
\caption{Overview of the system.
S1 and S2 denote stages, and R and A denote the reason and answer phases.
Arrows show how the S1:A pool is provisioned.
}
\label{fig:overview}
\end{figure}

Efficient MoE serving faces an inherent tension: batching increases throughput but erodes the sparsity that makes each token execution cheaper.
To ease the tension, we propose a system that induces and then exploits expert locality for efficient MoE serving.
Expert locality is important for MoE serving
because the decode step
is affine in the number of experts its batch activates,
as shown in \Cref{fig:step-vs-reads}.
Notably, the slope, the per-expert read time set by the hosting memory's bandwidth, remains nearly constant across batch sizes: about 62$\mu$s for CPU DRAM, 1.1$\mu$s for Qwen-35B on H100 HBM, and 2.9$\mu$s for Qwen-397B on H200 HBM.

\Cref{fig:overview} shows the overview of our system design.
Agent workflows declare the functional role (stage) of each LLM request.
The \slice information tells the inference engine which experts a request will likely select as soon as it arrives.
This requires neither a trained predictor nor model changes, since the expert activation pattern exists across \slices (\Cref{sec:mot-pattern}).
Hence, the API between agents and serving engines needs to carry only the stage
of each call.

The dispatcher sends each request to the pool of its reason \slice and moves the request to the pool of its answer \slice at \texttt{</think>} (\Cref{sec:dispatch-rad}).
Each pool provisions the expert working set of its \slice in advance, keeping it in HBM under CPU DRAM offloading and properly spreading it across the GPUs of each EP group under expert parallelism (\Cref{sec:provisioning}).

%% file: figures/system_overview.tex
\definecolor{rwedge}{HTML}{18384F}
\definecolor{rwa}{HTML}{2A78D6}
\definecolor{rwb}{HTML}{EB6834}
\tikzset{
  rwtext/.style={font=\normalsize\sffamily, text=rwedge, inner sep=1pt},
  rwsmall/.style={font=\small\sffamily, text=rwedge, inner sep=1pt},
  rwnote/.style={rwtext, text=rwedge!75},
  rwref/.style={font=\small\sffamily, text=rwedge!70, inner sep=1pt},
  rwlayer/.style={font=\footnotesize\sffamily, text=rwedge!80, rotate=90, inner sep=1pt},
  rwband/.style={draw=rwedge!45, fill=rwedge!4, line width=0.6pt, rounded corners=3pt},
  rwsub/.style={draw=rwedge!40, fill=white, line width=0.5pt, rounded corners=2pt},
  rwagent/.style={draw=rwedge!40, fill=white, line width=0.4pt, rounded corners=2pt},
  rwgpu/.style={draw=rwedge!70, fill=rwedge!8, line width=0.5pt, rounded corners=1pt},
  rwstage/.style={draw=rwedge!70, line width=0.4pt, rounded corners=1pt},
  rwtool/.style={draw=rwedge!70, fill=white, line width=0.4pt, rounded corners=1pt},
  rwcard/.style={draw=rwedge, fill=white, line width=0.5pt},
  rwtag/.style={draw=rwedge, line width=0.5pt},
  rwcell/.style={draw=rwedge!60, line width=0.3pt},
  rwwf/.style={draw=rwedge!70, line width=0.4pt, -{Stealth[length=2.5pt,width=2.5pt]}},
  rwflow/.style={draw=rwedge, line width=0.7pt, -{Stealth[length=3.5pt,width=3.5pt]}},
  rwmove/.style={line width=1.1pt, -{Stealth[length=4pt,width=4pt]}},
  pics/rwexp/.style={code={\draw[rwcell, fill=#1] (0,0) rectangle (0.2,0.25);}},
  pics/rwgrid/.style 2 args={code={
    \foreach \i in {0,...,7} { \pic at (\i*0.23,0) {rwexp=white}; }
    \foreach \i in #2 { \pic at (\i*0.23,0) {rwexp=#1}; }
  }},
  pics/rwagentrun/.style={code={
    \draw[rwstage, fill=rwa!30] (0,0) rectangle (0.55,0.36); \node[rwtext] at (0.275,0.18) {S1};
    \draw[rwwf] (0.55,0.18) -- (0.725,0.18);
    \draw[rwtool] (0.725,0) rectangle (1.225,0.36);
    \draw[rwwf] (1.225,0.18) -- (1.4,0.18);
    \draw[rwstage, fill=rwb!30] (1.4,0) rectangle (1.95,0.36); \node[rwtext] at (1.675,0.18) {S2};
    \draw[rwwf] (1.55,0) -- (1.55,-0.13) -- (0.4,-0.13) -- (0.4,0);
  }},
  rwbus/.style={line width=0.6pt},
  rwjump/.style={line width=0.6pt, preaction={draw=white, line width=2.4pt}},
  pics/rwcallr/.style 2 args={code={
    \draw[rwtag, fill=#1] (0,0) rectangle (0.55,0.4);
    \node[rwtext] at (0.275,0.2) {#2};
    \draw[rwcard] (0.55,0) rectangle (1.05,0.4);
    \foreach \l in {0.12,0.2,0.28} { \draw[rwedge!45, line width=0.5pt] (0.62,\l) -- (0.98,\l); }
  }},
  pics/rwpooln/.style n args={3}{code={
    \pgfmathsetmacro{\pw}{max(0.95, 0.24+#3*0.26+(#3-1)*0.06)}
    \pgfmathsetmacro{\gx}{(\pw-(#3*0.26+(#3-1)*0.06))/2}
    \draw[draw=#2, fill=#2!12, line width=0.7pt, rounded corners=2pt] (0,0) rectangle (\pw,0.8);
    \node[rwtext] at (\pw/2,0.57) {#1};
    \foreach \k in {1,...,#3} { \draw[rwgpu] ({\gx+(\k-1)*0.32},0.09) rectangle ({\gx+(\k-1)*0.32+0.26},0.33); }
  }},
  pics/rwgpu2/.style 2 args={code={
    \draw[rwgpu] (0,0) rectangle (0.51,0.35);
    \pic at (0.04,0.05) {rwexp=#1}; \pic at (0.27,0.05) {rwexp=#2};
  }},
}
\begin{tikzpicture}
  \draw[rwband] (0.45,6.05) rectangle (8.15,7.5);
  \node[rwlayer] at (0.2,6.775) {Application};
  \node[rwtext, anchor=west] at (0.6,7.23) {Agents: each stage issues LLM calls};
  \foreach \x in {0.775, 3.325, 5.875} {
    \draw[rwagent] (\x-0.175,6.18) rectangle (\x+2.125,7.0);
    \pic at (\x,6.43) {rwagentrun};
  }

  \draw[rwbus, draw=rwa] (1.050,5.88) -- (6.150,5.88);
  \foreach \x in {1.05, 3.6, 6.15} { \draw[rwbus, draw=rwa] (\x,6.43) -- (\x,5.88); }
  \foreach \x in {2.45, 5.0, 7.55} { \draw[rwjump, draw=rwb] (\x,6.43) -- (\x,5.76); }
  \draw[rwbus, draw=rwb] (2.450,5.76) -- (7.550,5.76);

  \draw[rwedge!60, dashed, line width=0.6pt] (0.0,5.4) -- (8.15,5.4);
  \node[rwtext, fill=white] at (0.26,5.4) {API};
  \node[rwref, fill=white] at (7.0,5.4) {\S3};
  \foreach \x/\y/\c/\s in {1.425/5.88/rwa/S1, 5.020/5.76/rwb/S2} {
    \draw[rwflow, draw=\c] (\x,\y) -- (\x,5.62);
    \pic at (\x-0.275,5.2) {rwcallr={\c!45}{\s}};
    \draw[rwflow, draw=\c] (\x,5.18) -- (\x,4.89);
  }

  \draw[rwband] (0.45,1.35) rectangle (8.15,5.0);
  \node[rwlayer] at (0.2,3.175) {Inference engine};

  \draw[rwsub] (0.6,3.15) rectangle (8.0,4.87);
  \node[rwtext, anchor=west] at (0.72,4.62) {\Slice-aware request dispatch};
  \node[rwref, anchor=east] at (7.9,4.62) {\S5};
  \draw[rwmove, draw=rwa] (1.425,4.42) -- (1.425,4.12);
  \pic at (0.855,3.3) {rwpooln={S1:R}{rwa}{3}};
  \pic at (3.295,3.3) {rwpooln={S1:A}{rwa}{1}};
  \draw[rwmove, draw=rwa] (2.045,3.6) -- (3.245,3.6);
  \node[rwsmall, font=\scriptsize\ttfamily, anchor=south] at (2.645,3.65) {</think>};
  \draw[rwmove, draw=rwb] (5.020,4.42) -- (5.020,4.12);
  \pic at (4.545,3.3) {rwpooln={S2:R}{rwb}{1}};
  \pic at (6.795,3.3) {rwpooln={S2:A}{rwb}{2}};
  \draw[rwmove, draw=rwb] (5.545,3.6) -- (6.745,3.6);
  \node[rwsmall, font=\scriptsize\ttfamily, anchor=south] at (6.145,3.65) {</think>};

  \draw[rwsub] (0.6,1.5) rectangle (8.0,3.0);
  \node[rwtext, anchor=west] at (0.72,2.78) {Provisioning S1:A's experts in advance};
  \node[rwref, anchor=east] at (7.9,2.78) {\S6};
  \draw[rwa!80, dashed, line width=0.8pt, -{Stealth[length=3.5pt,width=3.5pt]}] (3.770,3.3) -- (3.770,2.95);
  \node[rwnote, anchor=west, font=\small\sffamily] at (0.72,2.3) {offloading};
  \draw[rwgpu, fill=white] (2.27,2.1) rectangle (5.2,2.5);
  \node[rwsmall, anchor=west] at (2.31,2.3) {DRAM};
  \pic at (3.3,2.175) {rwgrid={rwa!80}{{1,4,6,7}}};
  \draw[rwflow] (5.27,2.3) -- (5.6,2.3);
  \draw[rwgpu] (5.67,2.1) rectangle (7.5,2.5);
  \node[rwsmall, anchor=west] at (5.71,2.3) {HBM};
  \foreach \i in {0,...,3} { \pic at (6.52+\i*0.23,2.175) {rwexp=rwa!80}; }
  \node[rwnote, anchor=west, font=\small\sffamily] at (0.72,1.775) {EP};
  \foreach \g/\a/\b in {0/white/rwa!80, 1/white/white, 2/rwa!80/white, 3/rwa!80/rwa!80} {
    \pic at (2.98+\g*0.57,1.6) {rwgpu2={\a}{\b}};
  }
  \draw[rwflow] (5.27,1.775) -- (5.6,1.775);
  \foreach \g in {0,...,3} { \pic at (5.67+\g*0.57,1.6) {rwgpu2={rwa!80}{white}}; }

  \draw[rwband] (0.45,0.0) rectangle (8.15,1.2);
  \node[rwlayer] at (0.2,0.6) {Model};
  \node[rwtext, anchor=west] at (0.6,0.95) {Each slice has its own experts};
  \node[rwref, anchor=east] at (7.9,0.95) {\S3};
  \foreach \x/\c/\s/\hr/\ha in {1.0/rwa/1/{0,2,3,5}/{1,4,6,7}, 4.45/rwb/2/{0,3,5,6}/{1,2,4,7}} {
    \node[rwtext, anchor=west] at (\x,0.6) {S\s:R};
    \pic at (\x+0.95,0.475) {rwgrid={\c!30}{\hr}};
    \node[rwtext, anchor=west] at (\x,0.22) {S\s:A};
    \pic at (\x+0.95,0.095) {rwgrid={\c!80}{\ha}};
  }

  \begin{scope}[shift={(0.6,-0.42)}]
    \pic at (0,0) {rwexp=rwa!80}; \pic at (0.23,0) {rwexp=rwb!80};
    \node[rwsmall, anchor=west] at (0.48,0.125) {hot expert of a \slice};
    \pic at (3.6,0) {rwexp=white};
    \node[rwsmall, anchor=west] at (3.85,0.125) {other expert};
    \draw[rwgpu] (6.2,0.0) rectangle (6.52,0.25);
    \node[rwsmall, anchor=west] at (6.6,0.125) {GPU};
  \end{scope}
\end{tikzpicture}

%% file: sections/dispatch.tex
\section{\Slice-Aware Request Dispatch}
\label{sec:dispatch}

This section presents \slice-aware request dispatch, which
lets the \slice rather than the request determine where each token is generated
so that each GPU's expert working set follows its \slice and is known before its requests arrive.
We describe how the dispatcher assigns a request to the pool of its reason \slice at arrival, migrates it to the pool of its answer \slice at \texttt{</think>}, and sizes the pools for each \slice.

\subsection{Dispatch at Arrival}
\label{sec:dispatch-arrival}

Throughout this paper, a batch is \emph{homogeneous} if all its requests share one \slice, and \emph{heterogeneous} otherwise.
To form homogeneous batches, the dispatcher divides the decode GPUs into disjoint pools, one per \slice.
Each pool consists of instances, where an instance can be a GPU that holds the whole model, a GPU with CPU DRAM offloading, or an EP group of several GPUs.

The dispatcher does not partition pools by other metadata such as user id, program id, next stage, or decode position.
Even when an agent's workflow determines the next call, the engine cannot know its destination machine or arrival time because it follows tool calls with unpredictable latency.
A program's requests and a user's requests also span stages, so grouping by a program or a user also mixes \slices.
Decode-position ranges, such as early, middle, and late tokens, lack natural boundaries.
Adding ranges makes pools more specific but reduces requests per pool and increases boundary crossings, each requiring migration or mixing ranges within a batch.
By contrast, a request's stage remains fixed, and its phase changes only once during decode, at the model-generated \texttt{</think>}.
Our dispatcher partitions pools by \slice because the \slice changes at most once.

This decision requires no inspection of the request.
When a request arrives, the dispatcher groups requests by their \slice, which determines their expert working sets (\Cref{sec:mot-pattern}), and reads only the stage that arrives with each request.
Then each request is dispatched to a GPU of the pool of its first reason \slice.
As a result, the pool of a \slice receives the requests of its stage from all programs and users, and the decision is made before the prefill.
The same decision therefore also applies to the prefill workers (\Cref{sec:eval-prefill}) and to the sizes of the pools (\Cref{sec:dispatch-pool}).

\subsection{Reason-Answer Disaggregation}
\label{sec:dispatch-rad}
Unlike the stage, the phase of a request changes at \texttt{</think>}, and the reason and answer \slices of a stage own different expert blocks (\Cref{sec:mot-pattern}).
A naive dispatch keeps the request in its reason pool until it completes.
However, the answer tokens of the request then join a batch of reason tokens, and the batch activates more experts than homogeneous batches.
Therefore, the dispatcher moves the request to the pool of the answer \slice of its stage when the reasoning parser detects \texttt{</think>}.
This extends PD disaggregation, which splits a request where its demand changes from compute to memory bandwidth, to the point within decode where its expert working set changes.
Unlike the boundary of PD disaggregation, this point exists only in MoE models.
In a dense model, reason and answer tokens read the same weights, so a split at \texttt{</think>} would add a transfer without reducing any reads.
As in PD disaggregation, the reason and answer pools of a stage form a pipeline, in which the answer pool receives the requests that the reason pool completes at \texttt{</think>}.

Reason-answer (RA) migration reuses the KV transfer path of PD disaggregation, with the reason worker in the role of a prefill worker.
When the request samples \texttt{</think>}, the reason worker parks it and waits until the answer worker allocates its KV cache.
The reason worker then sends the KV cache, the recurrent state, and the next input token of the request in a single transfer.
It releases its copy when the transfer completes, and the answer worker continues decoding from the next input token.
As a result, the request generates the same tokens as on a single decode worker.
\Cref{sec:rad-impl} describes how the migration keeps overlap scheduling.

RA migration moves KV cache and recurrent state once per request, and its cost is amortized over all answer tokens of the request (\Cref{sec:eval-migration}).
Note that a stage gains from the migration only when its answer \slice decodes enough tokens to amortize this cost.
The dispatcher therefore migrates only the requests of the stages that have an answer pool, and otherwise answer \slices are generated in their reason pool.

\subsection{GPU Pools across \Slices}
\label{sec:dispatch-pool}

Since model providers aggregate requests from many users and agents, we assume there are sufficient requests for all \slices, although the share of them need not be uniform~\cite{capeff-isolation}.
Every GPU of a pool thus runs at the largest batch size at which its \slice meets the TBT budget.
Unlike in a dense model, this batch size differs across \slices, since a decode step reads only the experts that its batch activates (\Cref{fig:step-vs-reads}).
For example, under CPU DRAM offloading with a TBT budget of 100\,ms on Qwen-397B, a GPU serving a single \slice batches 1.09$\times$ to 2.06$\times$ as many requests as a GPU serving heterogeneous batches, depending on the \slice.

The dispatcher divides the GPUs across stages by their shares of requests in a profiled trace, since the structure of a workflow sets how often it calls each stage.
Within a stage, the dispatcher divides the GPUs between the reason and answer pools by their decode tokens in the trace.
Although the number of requests of each stage varies over time, their shares in the trace stay similar in most cases, so this paper assumes a fixed ratio of the pools.
When the shares change significantly at run time, adjusting the ratio dynamically can further improve the throughput, as PD disaggregation adjusts the ratio of prefill and decode workers.

%% file: sections/provisioning.tex
\section{\Slice-Aware Expert Provisioning}
\label{sec:provisioning}

Prior MoE serving systems provision the experts that are hot on average~\cite{fiddler,deepep} or react to the routing at run time~\cite{mixtral-offloading, moe-infinity}, assuming that the average or the recent past predicts the working set of a batch.
However,
a batch that mixes \slices activates the union of their expert blocks, which grows toward every expert of a layer as the batch grows.
Therefore, the provisioned experts can be only as
specific as the
batch that they serve.

\textbf{Provisioning Needs the \Slice.}
Since each pool serves a single \slice (\Cref{sec:dispatch}), our system
provisions the expert working set of the \slice before its requests arrive.
In the case of CPU DRAM offloading, this takes the form of slice-aware expert caching.
In a multi-GPU scenario with EP, this takes the form of slice-aware expert placement.

\subsection{\Slice-Aware Expert Caching}
\label{sec:prov-offload}
\label{sec:cs1}

Under CPU DRAM offloading, which serves an MoE model larger than HBM on a single GPU (\Cref{sec:bg-moe}), the remaining HBM serves as an \emph{expert cache} that holds a subset of the experts~\cite{fiddler,moe-infinity,mixtral-offloading,promoe}.

\textbf{Cost of a decode step.}
\label{sec:cs1-cost}
Every miss in the expert cache reads an expert from CPU DRAM over the CPU--GPU link on the critical path, so the hit rate of the cache determines the TBT (\Cref{fig:step-vs-reads} (a)).
With the expert caching in prior work~\cite{moe-infinity} on 80\% of HBM, keeping every expert in HBM would make decoding 4.2$\times$ faster at $B=64$.

\begin{figure}[t]
\centering
\includegraphics[width=\columnwidth]{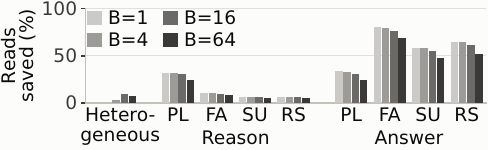}
\caption{Reads from CPU DRAM saved by the per-\slice cache over the global frequency cache, for homogeneous batches of each \slice and for heterogeneous batches that contain every \slice in the proportion of the trace (ReAct on HotpotQA, Qwen-397B).
Both caches keep the same number of experts per layer in HBM.}
\label{fig:cs1-composition}
\end{figure}

A cache built from the tokens of one \slice holds more of the experts that these tokens select than a cache built from all tokens, but a forward pass reads the union of the missed experts over all requests in its batch.
When a batch mixes \slices, this union spans the hot experts of every \slice in it, and no single cache can hold them.
\Cref{fig:cs1-composition} shows that a per-\slice cache saves up to 80\% of the reads from CPU DRAM for a batch of a single \slice, but less than 10\% for a batch that mixes all \slices at $B \ge 4$.
Since both caches keep the same number of experts, the composition of the batch alone decides whether the per-\slice cache pays off.

\textbf{Caching policy.}
\label{sec:cs1-cache}
Motivated by \Cref{sec:mot-pattern}, the proposed caching predicts the experts of a request from its \slice when the request arrives.
For each \slice, we count how often each expert is selected by its decode tokens in profiled requests at each layer, and sort the counts into a frequency table.
A GPU dedicated to a \slice keeps the hottest experts of each layer of its table in HBM, where the number of cached experts is the largest one fitting beside the KV cache and recurrent state of its batch.
The tables are small, with 250K counters for Qwen-397B, and are built offline.

Although the table is a simple predictor, it is as accurate as a predictor that observes the request at run time.
Compared to prior work using inter-layer correlation for next-layer prediction~\cite{moe-infinity}, our policy achieves up to 1.84$\times$ the recall of that work, which matches the expert activations of a request against those of previous requests.
In other words, the \slice moves the prediction from run time to the arrival of the request.
Adding the activation history of the request could further improve the recall, but the history changes at every decode step and differs across the requests in a batch.
The proposed caching therefore uses the table alone and keeps the cached experts static.

\subsection{\Slice-Aware Expert Placement}
\label{sec:prov-ep}
\label{sec:cs2}

Under expert parallelism, each GPU of an EP group decodes its own
batch
with data-parallel attention and exchanges its tokens with the other GPUs at each MoE layer.
Each GPU reads every activated expert that it holds, and the inter-GPU communication starts after the slowest GPU finishes its expert computation.

\textbf{Cost of a decode step.} The experts that the busiest GPU reads set the decode step under expert parallelism~\cite{metro};
on Qwen-397B with EP across four H200s, these experts explain 89\% of the latency variability
in the decode step at each batch size (\Cref{fig:step-vs-reads} (c)).
Reducing the inter-GPU communication by 20\% shortens the step by only 0.7\%, so
expert placement optimizes for the expert reads of the busiest GPU rather than the communication.

\textbf{Expert locality across an EP group.}
\label{sec:cs2-locality}
Under expert parallelism, the experts that a GPU reads depend on the batch of its whole group, since the tokens of every request in the group reach the GPU that holds their experts.
A naive dispatch dedicates the data-parallel ranks of one group to different \slices.
However, the group then still decodes a heterogeneous batch, which activates nearly every expert of a layer, so each GPU reads as many experts as without the dispatch under any placement.
Therefore, the dispatcher of \Cref{sec:dispatch} assigns whole EP groups to each \slice and spreads the requests of the \slice evenly across the ranks of its groups.
Each GPU of a group reads only its share of the block of the \slice, and the expert placement determines this share.

\textbf{Placement policy.}
\label{sec:cs2-placement}
To spread the block of each \slice evenly, we build one placement per \slice offline.
We first balance the expert frequency table of the \slice (\Cref{sec:cs1-cache}) across the GPUs.
We then replay profiled decode steps of the \slice and swap two experts between GPUs whenever the swap shortens the time of the slowest GPU, estimated by a linear function of its expert reads and received tokens fitted on measured decode steps.
This objective follows prior work~\cite{metro}, which balances the activated experts of each GPU rather than its tokens.
The placement only permutes the experts within the group and replicates none of them, so the HBM footprint of each GPU stays unchanged.

%% file: sections/impl.tex
\section{Implementation}
\label{sec:impl}

We implement the design in SGLang~\cite{sglang} with about 1,000 lines of Python and 20 lines of CUDA, plus 250 lines of offline tools that build the frequency tables and the placements.

\begin{figure*}[t]
\centering
\includegraphics[width=\textwidth]{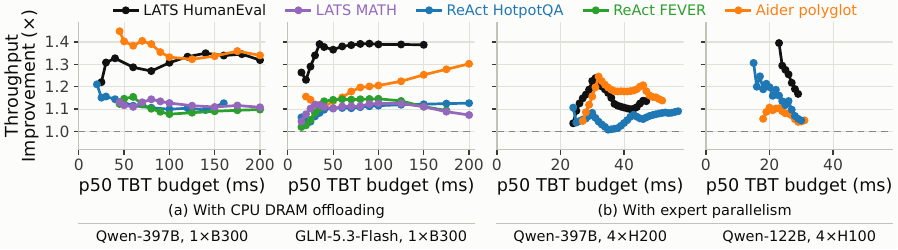}
\caption{Decode throughput improvement over the baseline at equal median TBT.
CPU DRAM offloading experiments run on one B300 GPU.
The Qwen-122B line under expert parallelism also uses the \slice-aware expert placement of \Cref{sec:cs2-placement}.}
\label{fig:eval-gain}
\end{figure*}

\textbf{Agentic metadata and dispatch.}
\label{sec:dispatch-impl}
We add an optional stage field to SGLang's native and OpenAI-compatible API requests, set by agent workflows with one line per call site.
No phase field is needed, as the scheduler compares each sampled token against the reasoning parser's \texttt{</think>} token ID.
It dispatches each stage's requests to instances in its \slice's pool, or round-robin across all pools' instances if no stage is provided.
All evaluated requests originate from agent workflows and carry their stages.

\textbf{Reason-Answer (RA) migration.}
\label{sec:rad-impl}
We extend PD disaggregation with reason and answer workers.
A reason worker receives requests from prefill workers as a decode worker and, similar to prefill workers, forwards them to answer workers.
When a reason worker samples \texttt{</think>}, it finishes the request with a handoff status and keeps its KV cache.
Our
load balancer resubmits the request to an answer worker of the same stage, specifying the reason worker as the transfer source and preserving a single client output stream.

RA migration must account for overlap scheduling, which launches each decode step before processing the previous step's output.
When the reason worker detects \texttt{</think>}, the next step taking it as input is already in flight.
In hybrid models such as Qwen-397B, this step overwrites recurrent state in place; the answer worker would process \texttt{</think>} on state already incorporating it, generating different tokens.

Disabling overlap scheduling avoids this but stalls migration under concurrent requests.
We instead retain overlap scheduling by draining the request on the reason worker, letting its in-flight step finish.
The transferred KV cache and recurrent state then cover all tokens up to \texttt{</think>}, and the token that this step samples becomes the first token that the answer worker emits.
Thus, the request still generates the same token sequence as on a single decode worker without reason-answer migration.

\textbf{Expert provisioning.}
\label{sec:cs1-impl}
\label{sec:cs2-impl}
Under CPU DRAM offloading, we keep uncached experts in GPU-addressable pinned host memory for in-place reads by the fused MoE kernel.
SGLang's existing offloading instead copies every expert in each offloaded layer into HBM before every forward pass, taking much longer.
Each layer sums two fused MoE modules' outputs, one for HBM experts and one for host-memory experts.
Both receive all tokens, assigning zero routing weights to those routed to the other module.
Fixed kernel shapes and cached experts eliminate data-dependent host control flow and enable CUDA graphs.

%% file: sections/evaluation.tex
\section{Evaluation}
\label{sec:evaluation}

\subsection{Experimental Setup}
\label{sec:eval-setup}

We evaluate our system with SGLang, the TensorRT-LLM MHA backend on Blackwell GPUs, the FlashAttention-3 backend on Hopper GPUs, and the Triton fused MoE kernel, with CUDA graphs enabled.
We use a B300 GPU for CPU DRAM offloading experiments, and four Hopper GPUs with data parallel attention and the low-latency mode of DeepEP for all-to-all communication for expert parallelism scenarios.
On single-GPU instances, we use a single GPU that can hold the whole model.

\input{tables/models}

Following prior work~\cite{demystifying}, we evaluate ReAct~\cite{react} on HotpotQA~\cite{hotpotqa} and FEVER~\cite{fever}, and LATS~\cite{lats} on HumanEval~\cite{humaneval} and MATH~\cite{math-dataset}.
We also evaluate the Aider coding agent~\cite{aider} on its official leaderboard's Polyglot benchmark~\cite{polyglot}.
\Cref{fig:agent-engines} describes these workflows; \Cref{tab:models} lists the evaluated MoE models.
The baseline decodes heterogeneous batches with prior work's expert caching policy for CPU DRAM offloading and SGLang's expert placement.
For a fair comparison, the baseline and ours keep the same number of experts in HBM.

\subsection{Primary Results}
\label{sec:eval-latency}

\textbf{Throughput at Equal TBT.}
\label{sec:eval-throughput}
Since a serving system must meet a TBT budget, we compare systems via the decode throughput that each sustains within the same TBT budget.
For a budget $L$, we take $B(L)$ as the largest batch size whose median TBT stays within $L$.
At the same TBT, GPU decode throughput scales with batch size, so $B_i(L)/B_{\mathrm{base}}(L)$ gives the per-GPU gain of decoding only \slice $i$ over the baseline.
Our design assigns a share $g_i$ of the GPUs to each \slice $i$ as in \Cref{sec:dispatch-pool}: the request share of its stage in the trace, divided between the reason and answer \slices of the stage by their decode tokens.
The baseline runs heterogeneous batches on all GPUs.
Since every GPU runs at its largest batch size within the budget, the gain is $\sum_i g_i\, B_i(L) / B_{\mathrm{base}}(L)$.

\Cref{fig:eval-gain} (a) shows that our system improves the decode throughput under CPU DRAM offloading at every budget.
For example, our system improves the decode throughput by 1.11$\times$ to 1.38$\times$ for both Qwen-397B and GLM-5.3-Flash at a TBT budget of 60ms.
Within the common SLO TBT range from 40ms to 100ms, the gain ranges from 1.08$\times$ to 1.45$\times$.
The gain does not fade as longer TBT budgets admit larger batches.
At the longest budget of each line, the gain stays between 1.07$\times$ and 1.39$\times$.
With both models, LATS on HumanEval and Aider gain a median of 1.18$\times$ to 1.39$\times$ from 40ms to 100ms, whereas ReAct on both datasets and LATS on MATH gain 1.11$\times$ to 1.14$\times$.
Therefore, the gain depends more on the workflow than on the model, implying the importance of understanding how expert activation patterns are different across \slices.

\Cref{fig:eval-gain} (b) shows that our system also improves the decode throughput under expert parallelism.
Since Qwen-397B exceeds the HBM of four H100 GPUs, we serve it on four H200 GPUs.
Our system improves the decode throughput of Qwen-397B by 1.23$\times$ for LATS on HumanEval and 1.16$\times$ for Aider at a TBT budget of 30ms.
Over all budgets, the median gain ranges from 1.06$\times$ to 1.40$\times$.
These gains are large given that the dispatch and the placement shorten the decode step by only 4.5\% to 7.3\%.
This is because the TBT of an EP group grows slowly with the batch size, so a small cut in the decode step admits many more requests within the same budget.

\begin{figure}[htb]
\centering
\includegraphics[width=\columnwidth]{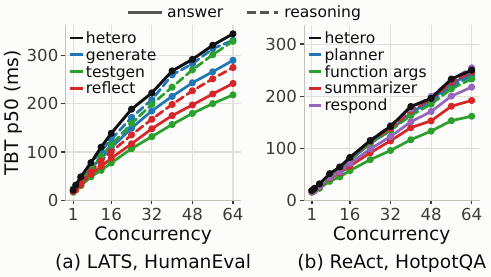}
\caption{TBT against the batch size for Qwen-397B on a B300 GPU with CPU DRAM offloading.
Each colored line is the homogeneous batch with its per-\slice cache, where the color marks the stage and the line style marks the phase.
The black line is the heterogeneous batch with the expert cache from~\cite{moe-infinity}.}
\label{fig:eval-tbt}
\end{figure}

\input{tables/ablation}

\textbf{Decode Latency of Each \Slice.}
\Cref{fig:eval-tbt} explains the gain of \Cref{fig:eval-gain} through the TBT of each \slice under CPU DRAM offloading.
Each curve crosses a TBT budget $L$ at the batch size $B_i(L)$ of the gain, so a \slice whose curve lies lower serves a larger batch within the budget.
Homogeneous batches of LATS on HumanEval lower the TBT by up to 18\% at the batch sizes of these budgets, while those of ReAct on HotpotQA lower it by up to 9\%.
Thus, our system improves the throughput of LATS by 1.27$\times$ to 1.33$\times$ in this range, but that of ReAct by only 1.10$\times$ to 1.14$\times$.

\subsection{Ablation Study}
\label{sec:eval-ablation}

\begin{figure}[t]
\centering
\includegraphics[width=\columnwidth]{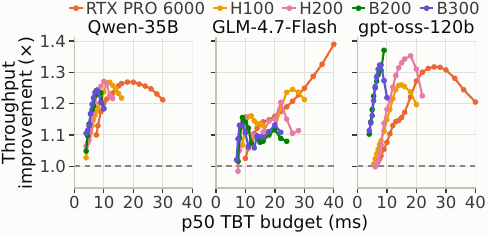}
\caption{Decode throughput improvement at equal TBT for LATS on HumanEval on one GPU that holds every expert.
Reasoning is disabled, so each stage forms one \slice, and gpt-oss-120b runs at its lowest reasoning effort.}
\label{fig:eval-single-gpu}
\end{figure}

In \Cref{tab:ablation}, \slice-aware dispatch alone serves homogeneous batches using the baseline's expert cache or placement; provisioning alone serves heterogeneous batches using a cache or placement built for their mix.
Under CPU DRAM offloading, they pay off only together, yielding up to 1.45$\times$ gains.
Provisioning alone changes nothing because the heterogeneous mix's cache equals the baseline's global frequency cache.
Dispatch alone gains little: homogeneous batches still miss their \slice's hot experts that are not globally hot, which only per-\slice caching keeps in HBM.
Under expert parallelism, each helps independently, and their gains compound up to 1.40$\times$.
They reduce different factors determining the busiest GPU's expert reads, which set decode step time: dispatch reduces distinct experts read across the group, while placement distributes them evenly across GPUs.

\textbf{Single-GPU Instances.}
\Cref{fig:eval-single-gpu} shows that \slice-aware dispatch pays even when one GPU holds every expert in its HBM, because a decode step still reads every expert that its batch activates.
Across three model families and five GPUs, it improves the throughput by a median of 1.09$\times$ to 1.31$\times$ over the budgets that admit $B \ge 16$.
In general, the gain follows the batch size that a budget admits.
For example, in Qwen-35B and gpt-oss-120b, it peaks at 1.24$\times$ and 1.37$\times$ at $20 \le B \le 60$ and shrinks for smaller and larger batches, and faster GPUs reach the same peak at tighter budgets.

\subsection{Comparison with Dynamic Expert Caching}
\label{sec:eval-hit}

\begin{figure}[t]
\centering
\includegraphics[width=\columnwidth]{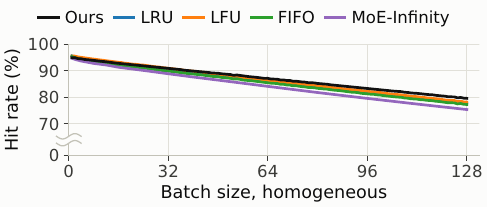}
\caption{Hit rate of the expert cache on homogeneous batches of ReAct on HotpotQA with Qwen-397B, with the same HBM budget for every policy.}
\label{fig:eval-hit-policy}
\end{figure}

To justify our \slice-aware expert caching and provisioning policies, \Cref{fig:eval-hit-policy} compares the hit rate of our per-\slice cache with those of dynamic replacement policies on homogeneous batches at the same HBM budget.
A dynamic policy admits every missed expert, evicting another to make room, such that a rarely used expert can displace one that the \slice uses often. A larger batch activates a wider range of experts and thus displaces more frequently used experts.
In contrast, our cache keeps the experts that the \slice uses often in HBM and reads the rare ones from CPU DRAM without admitting them. It thus never evicts and then re-reads a frequently used expert from CPU DRAM, so its lead grows with the batch size.
This lead matters as large-scale inference providers continue to look for ways to drive the infrastructure to higher batch sizes for increased throughput.

\subsection{Overhead of Reason-Answer Disaggregation}
\label{sec:eval-migration}

The migration in RA disaggregation costs about as much as the PD transfer that every request already incurs.
For Qwen-397B, the 183MB recurrent state dominates both transfers; across workloads, median RA transfer sizes exceed the same requests' PD transfers by only 3\%–19\%.
Since each request migrates only once, the end-to-end migration latency on a B300 GPU, including answer worker allocation, is only 0.22\% of a decode step.
Cost depends on scheduling rather than bytes moved.
With 16 concurrent requests, draining the in-flight step limits the \texttt{</think>} stall to 470ms, versus 22.4s without overlap scheduling.
PD disaggregation similarly stalls for 24.4s when its decode worker disables overlap scheduling.
RA disaggregation matches a single decode worker's generated tokens in all measured configurations with $B=1$.

\subsection{Improvement in Prefill Phase}
\label{sec:eval-prefill}

\begin{figure}[htb]
\centering
\includegraphics[width=\columnwidth]{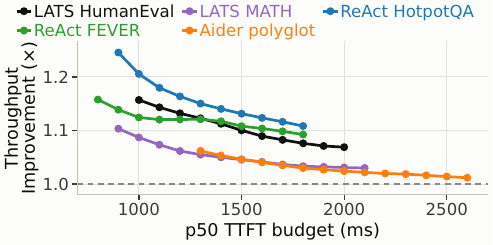}
\caption{Prefill throughput improvement over the baseline at equal median TTFT, for Qwen-397B on one B300 GPU with CPU DRAM offloading.}
\label{fig:prefill-equal-ttft}
\end{figure}

Since the dispatcher knows the stage of a request before its prefill,
our system can also dispatch prompts to prefill workers by stage.
We evaluate Qwen-397B on one B300 GPU with CPU DRAM offloading (\Cref{fig:prefill-equal-ttft}), varying SGLang's prefill chunk size to measure throughput across TTFT budgets.
Throughput improves by 1.09\(\times\)--1.21\(\times\) at a p50 TTFT budget of 1\,s and 1.03\(\times\)--1.11\(\times\) at 1.8s.
Larger TTFT budgets admit larger chunks, whose compute time grows with token count while their expert transfers from CPU DRAM grow more slowly.
Our dispatch reduces these transfers, so prefill benefits most under tight TTFT budgets.

%% file: tables/models.tex
\begin{table}[t]
\caption{Evaluated MoE models.}
\label{tab:models}
\centering
\small
\setlength{\tabcolsep}{1.8pt}
\begin{tabular}{@{}lccccc@{}}
\toprule
 & & & \multicolumn{3}{c}{Experts per layer} \\
\cmidrule(lr){4-6}
Model & Params & Layers & Top-$k$ & Routed & Shared \\
\midrule
GLM-4.7-Flash & 30B & 48 & 4 & 64 & 1 \\
Qwen3.5-35B-A3B & 35B & 40 & 8 & 256 & 1 \\
gpt-oss-120b & 117B & 36 & 4 & 128 & 0 \\
Mistral-Small-4-119B & 119B & 36 & 4 & 128 & 1 \\
Qwen3.5-122B-A10B & 122B & 48 & 8 & 256 & 1 \\
GLM-5.3-Flash & 321B & 45 & 8 & 288 & 1 \\
Qwen3.5-397B-A17B & 397B & 60 & 10 & 512 & 1 \\
\bottomrule
\end{tabular}
\end{table}

%% file: tables/ablation.tex
\begin{table}[t]
\caption{Decode throughput improvement over the baseline at equal median TBT.}
\label{tab:ablation}
\centering
\small
\setlength{\tabcolsep}{4pt}
\begin{tabular}{@{}lccc@{}}
\toprule
 & Offloading & \multicolumn{2}{c}{Expert parallelism} \\
\cmidrule(lr){2-2} \cmidrule(lr){3-4}
 & Qwen-397B & Qwen-397B & Qwen-122B \\
TBT budget & 40--200ms & 30--50ms & 20--30ms \\
\midrule
Dispatch & 1.01--1.07$\times$ &1.02--1.14$\times$ & 1.08--1.23$\times$ \\
Provisioning & 1.00$\times$ & 1.01--1.07$\times$ & 1.04--1.13$\times$ \\
Both & 1.32--1.45$\times$ & 1.10--1.24$\times$ & 1.17--1.40$\times$ \\
\bottomrule
\end{tabular}
\end{table}

%% file: sections/relatedwork.tex
\section{Related Work}
\label{sec:relatedwork}

Agentic serving systems expose workflow structure for dependency-based scheduling to reduce program latency~\cite{parrot, autellix}; however,
they overlook how a request's
role shapes MoE expert activation and thus its batch's step time (\Cref{sec:mot-opportunity}).
The \slice requires only each call's stage, not program dependencies, to determine batch composition and per-GPU expert provisioning.
The approaches are complementary: dependency-based scheduling decides
when calls run; the \slice decides where.
From a cost perspective, prior work on large-scale inference serving highlighted workload isolation as a fleet-lever for increasing capital efficiency with opportunities to further compound returns via narrow-band tailoring for isolated subsets~\cite{capeff-isolation}.
We introduce the \slice, a novel isolation mechanism for efficient serving of LLM agents on MoE models. Further, we demonstrate compounded gains in throughput via two novel tailoring techniques: \slice-aware expert caching and \slice-aware expert placement.

Prior MoE serving work profiles expert activations globally or by request features such as domain (coding, math, etc.), and reports expert imbalance~\cite{moe-infinity, sieve, mixtral-offloading, moetuner}.
This imbalance is used to determine expert placement and request grouping, or decisions are made at runtime from each request's tokens or prefill.
However, such profiles average over the stages of an agent task, which share a domain but activate different experts; requests also change expert blocks at \texttt{</think>} between reasoning and answering.
Domain inference or token- or prefill-based decisions also require the serving engine to process tokens from each of an agent's many requests before deciding.
In contrast, the \slice arrives with each request, allowing one table lookup to determine its pool and per-GPU expert provisioning before any token is read.
Most CPU DRAM offloading work also targets one local user; at
large-scale serving batch sizes, dynamic replacement underperforms our \slice-aware caching policy (\Cref{sec:eval-hit}).

%% file: sections/conclusion.tex
\section{Conclusion}
\label{sec:conclusion}

This paper shows that the role of an LLM request in an agentic workflow determines the experts that it activates.
Serving \slices
allows us to induce and then exploit increased expert locality, as each GPU pool knows its expert working set and provisions it in advance.
In SGLang, this improves the decode throughput at equal TBT by up to 1.40$\times$ under expert parallelism and 1.45$\times$ under CPU DRAM offloading.